\documentclass[preprint,12pt]{elsarticle}
\usepackage[utf8]{inputenc}
\usepackage[T1]{fontenc}     
\usepackage[english]{babel}  

\usepackage{amssymb}
\usepackage{amsmath}

\usepackage{graphicx}
\usepackage{xcolor}
\usepackage{color}
\usepackage{hyperref}
\usepackage{geometry}
\usepackage{subcaption}
\usepackage{comment}
\usepackage{amsthm}

\usepackage{microtype}
\usepackage{pgfplots}
\usepgfplotslibrary{groupplots}
\pgfplotsset{compat=1.18}

\newtheorem{theorem}{Theorem}
\newtheorem{proposition}{Proposition}

\newtheorem{corollary}{Corollary}
\newtheorem{remark}{Remark}

\newcommand{\Phiabc}{\Phi_{a,b,c}}
\newcommand{\F}{ {}_2F_1 }

\newcommand{\dd}{\,\mathrm{d}}
\newcommand{\Ccut}{\mathbb{C}\setminus(-\infty,0]}

\journal{Communications in Nonlinear Science and Numerical Simulation}

\begin{document}

\begin{frontmatter}



\title{A passive Gauss hypergeometric bridge between Havriliak–Negami and Tricomi relaxation} 


\author{Ivano Colombaro} 

\affiliation{organization={Faculty of Engineering, Free University of Bozen-Bolzano},
            addressline={via Bruno Buozzi 1}, 
            city={Bolzano},
            postcode={39100}, 
            country={Italy}}

\author{Marc Tudela-Pi}
\affiliation{Instituto de Microelectronica de Barcelona (IMB-CNM),  Consejo Superior de Investigaciones Cientificas (CSIC), Bellaterra, Spain}
\affiliation{CIBER-BBN, Instituto de Salud Carlos III, Madrid, Spain}

\begin{abstract}
Passive memory kernels are central to fractional relaxation, dielectric dispersion, viscoelasticity, electrochemical impedance, and anomalous transport. We study the Gauss-hypergeometric family $\Phi_{a,b,c}$ and classify its complete-monotonicity and Stieltjes parameter ranges.
For $0<a<1$, $1<b<2$, and $c>0$, $\Phi_{a,b,c}$ is completely monotone exactly when $c\ge p$, where $p=a-b+1$; for $p<0$ the Stieltjes condition is stricter and requires $c\ge a$. When $p>0$, the family has a positive beta-mixture representation: its boundary $c=p$ is the Havriliak--Negami (HN) susceptibility after fractional subordination, its diagonal $c=a$ is a Prabhakar symbol, and its confluent limit is Tricomi's function $U(a,b,z)$. For $c>p$, the base spectrum reaches arbitrarily small relaxation rates and the base memory kernel has an algebraic tail, whereas at the HN boundary the base spectrum has a positive threshold and the kernel decays exponentially. After fractional subordination with $0<\alpha<1$, the HN spectrum also reaches arbitrarily small rates, but its response has an integrable $t^{-1-\alpha}$ tail, while the $c>p$ response has a non-integrable $t^{\alpha(b-1)-1}$ tail. At fixed nondegenerate edge exponents, standard passive Prabhakar symbols have a symmetric logistic effective slope, whereas the Gauss family admits asymmetric transitions and, for $p<c<a$, a provably nonmonotone effective slope while remaining Stieltjes.
We derive the spectral density explicitly, separating these geometric results from consequences of general Stieltjes and Bernstein theory.
\end{abstract}



\begin{keyword}
Gauss hypergeometric function \sep Stieltjes functions \sep Passive relaxation \sep Havriliak-Negami model \sep Tricomi function \sep Prabhakar kernel 



\end{keyword}

\end{frontmatter}



\section{Introduction}

Linear memory laws provide a compact description of relaxation and transport in complex media~\cite{Mainardi2022book, jonscher1999}.
In dielectric spectroscopy, viscoelasticity, electrochemical impedance, biological tissues, and non-Markovian systems, the macroscopic response is often represented by a causal convolution kernel~\cite{Gripenberg1990VIFC, colombaro2026Besselbioimpedance, tudelapi2026Tricomibioimpedance}. 
Thermodynamic admissibility imposes strong constraints on such kernels, as in the Laplace domain, scalar relaxation laws are commonly required to be completely monotone, Stieltjes, complete Bernstein, or positive-real, depending on the chosen physical variable and network representation ~\cite{Mainardi2022book, Schilling2010bernstein, Widder1946Laplace, capelasoliveira2011MLrelaxation}. These conditions encode passivity, causality, and the existence of spectral or diffusive realizations. For the Gauss family studied here, we call $\Phi_{a,b,c}$ passive when it is a Stieltjes function; equivalently, its inverse Laplace kernel $k_{a,b,c}$ is completely monotone.

Two special-function hierarchies are particularly important in this setting. The first is the Mittag-Leffler or Prabhakar hierarchy. Its Laplace-domain symbols include the Cole--Cole, Davidson--Cole, Havriliak--Negami, and Prabhakar laws~\cite{giusti2020practicalguide, Gorenflo2020mittag}. A canonical Prabhakar-type symbol, associated with the three-parameter Mittag--Leffler function and encompassing the Havriliak--Negami form, has the form~\cite{prabhakar1971asingular}
\begin{equation}
G_{\alpha,\beta,\gamma}(s, -\lambda)
=
s^{\alpha\gamma-\beta}(s^\alpha+\lambda)^{-\gamma},
\label{eq:prabhakar-symbol}
\end{equation}
up to normalizing constants and scale factors. Here $\alpha\in(0,1]$, $\gamma>0$, and $\lambda>0$. For $\gamma>0$, complete monotonicity of the associated Prabhakar kernel $t^{\beta-1}E_{\alpha,\beta}^{\gamma}(-\lambda t^\alpha)$ holds for $0<\alpha\le1$ and $0<\alpha\gamma\le\beta\le1$~\cite{capelasoliveira2011MLrelaxation,mainardi2015completemonotonicity}. In~\cite{mainardi2015completemonotonicity}, this range is derived using the non-negativity of the spectral density. This criterion does not cover the completely monotone extensions with $\gamma<0$ exhibited by the present family. Thus complete monotonicity does not hold for arbitrary $\beta\in\mathbb R$.
This structure contains two asymptotic power-law edges, specifically, $s^{-\beta}$ as $s \to \infty$ and $s^{\alpha\gamma-\beta}$ as $s \to 0$, and an additional shape parameter $\gamma$ controlling the crossover between them.

The second hierarchy is based on Tricomi confluent hypergeometric function \(U(a,b,z)\)~\cite{tricomi1947funzioni}. In the admissible range of parameters $a\in(0,1)$ and $b\in(1,2)$, for $z \in \mathbb{C} \setminus (-\infty, 0]$, Tricomi kernels naturally separate the two asymptotic exponents~\cite{Olver2010NIST}, namely
\begin{equation}
U(a,b,z)\sim z^{-a},\qquad z\to\infty,
\label{eq:tricomi-high}
\end{equation}
and
\begin{equation}
U(a,b,z)\sim C_{a,b}z^{1-b},\qquad z\to0^+.
\label{eq:tricomi-low}
\end{equation}
Thus, \(a\) controls the fast, high-frequency edge, whereas \(b\) controls the slow, low-frequency edge and this fact makes Tricomi-type kernels attractive for modelling media in which the two edge exponents are independently tunable~\cite{tudelapi2026Tricomibioimpedance,colombaro2026Tricomi-math}. The Tricomi hierarchy has recently been shown to embed passive Bessel and Kelvin media as well \cite{colombaro2026kelvin}.

The Havriliak--Negami (HN) law is itself a special Prabhakar case, so our claim is not a connection among three unrelated hierarchies. The point is that one Gauss family contains the HN boundary, the Prabhakar diagonal, and the Tricomi limit, while its interior changes the continuous distribution of relaxation scales. For fixed two-edge exponents, the standard passive Prabhakar family changes the width and location of a logistic transition but cannot make its two logarithmic half-widths unequal. The Gauss family can do so and, in an additional passive sector, it can even make the effective slope nonmonotone. We establish these distinctions explicitly and do not claim exclusivity over all passive memory families.

Stieltjes representations of hypergeometric functions have a substantial literature. Karp and Prilepkina give sufficient conditions for complete monotonicity and Stieltjes representations, together with formulas for jumps across branch cuts~\cite{KarpPrilepkina2012hypergeometric,KarpPrilepkina2017applications}. Karp and L\'opez treat arbitrary parameter values through regularized representations~\cite{KarpLopez2017representations}. For $0<p<c$, the Stieltjes property of $\Phi_{a,b,c}$ follows from the positive beta mixture \eqref{eq:beta-rep}. The detailed comparison with these results is given in Remark~\ref{rem:literature}. We prove that $\Phi_{a,b,c}$ is completely monotone exactly when $c\ge p$ and determine its exact Stieltjes range. For $p<0$, the Stieltjes condition is strictly stronger, requiring $c\ge a$. Further contributions are the HN--Prabhakar--Tricomi organization of the family and its transition geometry. Complete Bernstein, L\'evy, and Sonine properties follow from general Stieltjes theory and are included as consequences rather than claimed as the main novelty.

\section{The Gauss-regularized Tricomi kernel}

We study the kernel
\begin{equation}
\Phiabc(z)
=
z^{-a}\,\F\!\left(a,p;c;-\frac{c}{z}\right),
\label{eq:phi-p}
\end{equation}
where we have defined $p=a-b+1$.
The principal branch is used for \(z^{-a}\), with the branch cut on \(( -\infty,0]\).


On the one hand, concerning the high-frequency edge, i.~e. as \(z\to\infty\), the Gauss function satisfies
\[
\F\!\left(a,p;c;-\frac{c}{z}\right)=1+O(z^{-1}),
\]
so that
\begin{equation}
\Phiabc(z)\sim z^{-a},
\qquad z\to\infty.
\label{eq:high-edge}
\end{equation}
Then the high-frequency exponent is controlled by \(a\), independently of \(b\) and \(c\).
On the other hand, as $z\to0^+$ and away from the degenerate boundary $p>0$, $c=p$, the large-argument continuation formula for the Gauss function gives the generic low-frequency term
\begin{equation}
\Phiabc(z)
\sim
C_{a,b,c}\, z^{1-b},
\qquad z\to0^+,
\label{eq:low-edge}
\end{equation}
with
\begin{equation}
C_{a,b,c}
=
\frac{\Gamma(c)\Gamma(b-1)}{\Gamma(a)\Gamma(c-a+b-1)}
\,c^{\,b-a-1}.
\label{eq:Cabc}
\end{equation}
At the excluded HN boundary, $C_{a,b,p}=0$ in the limiting sense and the exact identity is $\Phi_{a,b,p}(z)=(z+p)^{-a}$, so the singular low-frequency edge is absent. Elsewhere in the two-edge range, the low-frequency exponent is controlled by $b$ and $c$ changes its amplitude and transition geometry without changing either edge exponent.

\begin{remark}
[Consistency of the low-frequency amplitude]
The expression for $C_{a,b,c}$ will be seen to be consistent with three
independent checks, two of which anticipate results proved later.
As $c\to\infty$, the gamma-ratio asymptotics gives
$C_{a,b,c}\to\Gamma(b-1)/\Gamma(a)$, the coefficient in the Tricomi
asymptotic \eqref{eq:tricomi-low}. On the diagonal $c=a$ it gives
$C_{a,b,a}=a^{\,b-a-1}$, in agreement with the exact identity
\eqref{eq:prabhakar-diagonal}. For $p>0$ and $c>p$, it coincides with the $z\to0^+$ limit of the beta-mixture representation
\eqref{eq:beta-rep}.
\end{remark}

\section{Confluent limit and recovery of Tricomi memory}

The kernel \(\Phi_{a,b,c}\) converges to Tricomi's confluent hypergeometric function in the limit \(c\to\infty\). The formal mechanism is already visible at the level of the Gauss series \cite{Olver2010NIST, Slater1960confluent}
\begin{equation}
\F\!\left(a,p;c;-\frac{c}{z}\right)
=
\sum_{n=0}^{\infty}
\frac{(a)_n(p)_n}{(c)_n n!}
\left(-\frac{c}{z}\right)^n.
\label{eq:gauss-series}
\end{equation}
For fixed \(n\), the limit
\[
\frac{c^n}{(c)_n}\to1,
\qquad c\to\infty,
\]
so the finite-\(c\) Gauss series tends formally to the \({}_2F_0\) expansion associated with Tricomi function \(U(a,b,z)\), namely
\[
z^{-a}{}_2F_0\left(a,p;;-\frac{1}{z}\right).
\]

For $p>0$ and $c>p$, the positive beta-mixture representation gives a direct derivation of the confluent limit in this restricted case
\begin{equation}
\Phiabc(z)
=
\frac{1}{B(p,c-p)}
\int_0^1
 t^{p-1}(1-t)^{c-p-1}(z+ct)^{-a}\dd t,
\label{eq:beta-rep}
\end{equation}
where $B(p,c-p)$ is Euler's beta function, with $B(p,c-p)=\Gamma(p)\Gamma(c-p)/\Gamma(c)$.
By setting $u=ct$, the Beta density converges to a Gamma density as $c\to\infty$, and hence
\begin{equation}
\lim_{c\to\infty}\Phiabc(z)
=
\frac{1}{\Gamma(p)}
\int_0^\infty
 u^{p-1}e^{-u}(z+u)^{-a}\dd u.
\label{eq:gamma-limit}
\end{equation}
On the right-hand side of \eqref{eq:gamma-limit}, the integral is the Tricomi function
\begin{equation}
\frac{1}{\Gamma(p)}
\int_0^\infty
 u^{p-1}e^{-u}(z+u)^{-a}\dd u
=
U(a,b,z),
\qquad p=a-b+1.
\label{eq:U-integral}
\end{equation}
This beta-mixture argument applies only when $p>0$, and the Euler-integral argument below proves the limit for every real $p$.

For $p\le0$, the beta mixture \eqref{eq:beta-rep}, which uses $p$ as a beta parameter, is unavailable. The pointwise limit of the density can still be computed from \eqref{eq:rho-less}, for each fixed $x>0$ and eventually $x<c$, giving
\begin{equation}
\begin{aligned}
\rho_{\infty}(x)
&=\frac{\sin[\pi(b-1)]\Gamma(b-1)}{\pi\Gamma(a)}x^{1-b}{}_1F_1(p;2-b;-x)\\
&=\frac{\sin[\pi(b-1)]\Gamma(b-1)}{\pi\Gamma(a)}x^{1-b}e^{-x}{}_1F_1(1-a;2-b;x).
\end{aligned}
\label{eq:rho-limit}
\end{equation}
Applying Euler's transformation~\cite[Sect. 15.8]{Olver2010NIST}, the hypergeometric factor becomes $(1-x/c)^{c+b-2a-1}{}_2F_1(1-a,c-a;2-b;x/c)$. For fixed $x>0$, the standard confluent limit as $c\to\infty$ gives ${}_2F_1(1-a,c-a;2-b;x/c)\to{}_1F_1(1-a;2-b;x)$~\cite{Olver2010NIST}, while $(1-x/c)^{c+b-2a-1}\to e^{-x}$. The gamma ratio satisfies $\Gamma(c)/\Gamma(c-a+b-1)\sim c^{a-b+1}$ and Kummer's transformation yields the equivalent first expression. This density limit is a pointwise spectral check and by itself it does not establish convergence of Stieltjes transforms. The following Euler integral proves the kernel limit directly for every real $p$.
\begin{equation}
\Phi_{a,b,c}(z)=\frac{z^{-a}}{\Gamma(a)}\frac{\Gamma(c)}{\Gamma(c-a)c^a}\int_0^c u^{a-1}\left(1-\frac{u}{c}\right)^{c-a-1}\left(1+\frac{u}{z}\right)^{-p}\dd u,\qquad c>a.
\label{eq:euler-beta-a}
\end{equation}
This follows from Euler's representation of ${}_2F_1(a,p;c;-c/z)$ using the beta weight with parameter $a$. Interestingly, unlike \eqref{eq:beta-rep}, it requires no sign restriction on $p$. The prefactor $\Gamma(c)/(\Gamma(c-a)c^a)$ tends to $1$, while for $c\ge2(a+1)$ and $0<u<c$, we get
\begin{equation}
0\le\left(1-\frac{u}{c}\right)^{c-a-1}\le e^{-u/2}.
\end{equation}
On every compact subset of $\Ccut$, the remaining factor $z^{-a}(1+u/z)^{-p}$ is bounded by $C(1+u)^{\max(0,-p)}$, so that the integrand is dominated by an integrable multiple of $u^{a-1}e^{-u/2}(1+u)^{\max(0,-p)}$.
For a compact $K\subset\Ccut$, set $A_c=\Gamma(c)/[\Gamma(c-a)c^a]$ and extend $w_c(u)=(1-u/c)^{c-a-1}$ by zero for $u\ge c$. As $c\to\infty$, $A_c\to1$ and $w_c(u)\to e^{-u}$ for each fixed $u>0$. The bound in the preceding sentence holds with a constant $C_K$ independent of $c$ and $u$. The preceding integrable bound and dominated convergence applied to the difference of the integral representations give
\begin{equation}
\sup_{z\in K}\left|\Phi_{a,b,c}(z)-U(a,b,z)\right|
\le \frac{C_K}{\Gamma(a)}\int_0^\infty u^{a-1}(1+u)^{\max(0,-p)}\left|A_cw_c(u)-e^{-u}\right|\dd u.
\label{eq:ineq-limit}
\end{equation}
The right-hand side of \eqref{eq:ineq-limit} tends to zero as $c\to\infty$, allowing us to conclude
\begin{equation}
\lim_{c\to\infty}\sup_{z\in K}\left|\Phi_{a,b,c}(z)-U(a,b,z)\right|=0,
\end{equation}
so the convergence is locally uniform on $\Ccut$. Then, the limit is
\begin{equation}
\lim_{c\to\infty}\Phi_{a,b,c}(z)=\frac{z^{-a}}{\Gamma(a)}\int_0^\infty u^{a-1}e^{-u}\left(1+\frac{u}{z}\right)^{-p}\dd u=U(a,b,z),\qquad p=a-b+1.
\label{eq:tricomi-limit}
\end{equation}
This final identity is Tricomi's integral representation~\cite{Olver2010NIST}, first for $z>0$, then throughout $\Ccut$ by analyticity. This proves the confluent limit for all admissible signs of $p$, without analytic continuation in $p$ and without inferring transform convergence from pointwise density convergence.

\section{Stieltjes density and passivity}

The central positivity question is whether \(\Phi_{a,b,c}\) is a Stieltjes function. We use the Perron inversion formula and define
\begin{equation}
\rho_{a,b,c}(x)
=
-\frac{1}{\pi}\operatorname{Im}\Phiabc(-x+i0^+),
\qquad x>0.
\label{eq:rho-def}
\end{equation}
The cut structure naturally separates the density into two regions.

\medskip
\noindent We first prove Stieltjes positivity on the core parameter box $c\ge a$ and the exact range follows below.

\begin{proposition}[Stieltjes representation on the core box]
\label{prop:core-stieltjes}
Let the parameters satisfy the admissible box
\begin{equation}
0 < a < 1, \qquad 1 < b < 2, \qquad c \ge a.
\label{eq:box}
\end{equation}
Then the Gauss-hypergeometric memory kernel
\begin{equation}
\Phi_{a,b,c}(z) = z^{-a} \, {}_{2}F_{1}\left(a, a-b+1; c; -\frac{c}{z}\right), \quad z \in \mathbb{C} \setminus (-\infty, 0],
\label{eq:phi-theorem}
\end{equation}
is a Stieltjes function on $\mathbb{C} \setminus (-\infty, 0]$. Specifically, it admits the integral representation
\begin{equation}
\Phi_{a,b,c}(z) = \int_{0}^{\infty} \frac{\rho_{a,b,c}(x)}{z+x} \, dx,
\end{equation}
where the spectral density $\rho_{a,b,c}(x)$ is non-negative almost everywhere (a.e.) on $(0,\infty)$.
\end{proposition}

\begin{proof}[Proof outline]
The proof applies the Perron inversion formula to the boundary values of $\Phi_{a,b,c}$ and splits the resulting density at $x=c$. For $x>c$, the Gauss function is evaluated on $(0,1)$, while Euler's transformation gives a series with non-negative coefficients, including when $p<0$, see Section~\ref{ss:x>c}. For $0<x<c$, the continuation formula across the cut gives the density and a second Euler transformation again yields a series with non-negative coefficients, see Section~\ref{ss:x<c}. The density is therefore non-negative almost everywhere. Its local integrability at $x=c$ and at the endpoints, together with the vanishing of the endpoint contour arcs, is established below and yields the Stieltjes representation.
\end{proof}

\begin{remark}
Equations \eqref{eq:phi-theorem} and Proposition~\ref{prop:core-stieltjes} highlight the two-edge structure in the core box: $a$ and $b$ fix the high-frequency $z^{-a}$ and low-frequency $z^{1-b}$ exponents, while finite $c$ changes the low-frequency amplitude and transition geometry. The exact Stieltjes range, including the HN boundary and the additional region $p<c<a$, is given below.
\end{remark}

\subsection{Region \(x>c\)}
\label{ss:x>c}

For \(x>c\), the argument \(c/x\) lies in \((0,1)\). Therefore the Gauss function is real on the principal branch and only the factor \((-x+i0^+)^{-a}=x^{-a}e^{-i\pi a}\) contributes to the imaginary part. We obtain
\begin{equation}
\rho_{a,b,c}^{>}(x)
=
\frac{\sin(\pi a)}{\pi}
 x^{-a}
\F\!\left(a,p;c;\frac{c}{x}\right),
\qquad x>c.
\label{eq:rho-greater}
\end{equation}
In order to prove positivity, even when \(p<0\), we use Euler's transformation
\begin{equation}
\F(a,p;c;y)
=
(1-y)^{c-a-p}
\F(c-a,c-p;c;y),
\qquad 0<y<1 ,
\label{eq:euler-greater}
\end{equation}
and, under \eqref{eq:box}, we have
\[
c-a\ge0,
\qquad
c-p=c-a+b-1>0.
\]
Thus, the hypergeometric series in \eqref{eq:euler-greater} has non-negative coefficients for \(0<y<1\), and
\begin{equation}
\rho_{a,b,c}^{>}(x)\ge0,
\qquad x>c.
\end{equation}

\subsection{Region \(0<x<c\)}
\label{ss:x<c}

In the range \(0<x<c\), the hypergeometric argument crosses its branch cut. The continuation formula gives
\begin{equation}
\rho_{a,b,c}^{<}(x)
=
\frac{\Gamma(c)\Gamma(b-1)\sin[\pi(b-1)]}
{\pi\Gamma(a)\Gamma(c-a+b-1)}
 c^{\,b-a-1}x^{1-b}
\F\!\left(p,p+1-c;2-b;\frac{x}{c}\right),
\qquad 0<x<c.
\label{eq:rho-less}
\end{equation}
The prefactor is positive according to \eqref{eq:box}. It remains to show that the hypergeometric factor is non-negative. Again, Euler's transformation gives
\begin{equation}
\F(p,p+1-c;2-b;y)
=
(1-y)^{c+b-2a-1}
\F(1-a,c-a;2-b;y),
\qquad 0<y<1,
\label{eq:euler-less}
\end{equation}
and, since
\[
1-a>0,
\qquad
c-a\ge0,
\qquad
2-b>0,
\]
the transformed Gauss series has non-negative coefficients. Hence
\begin{equation}
\rho_{a,b,c}^{<}(x)\ge0,
\qquad 0<x<c.
\end{equation}

\begin{remark}[Comparison with related hypergeometric representations]
Karp and L\'opez give a positive generalized Stieltjes representation for ${}_2F_1(\sigma,p;c;-w)$ when $p>0$ and $c>p$~\cite{KarpLopez2017representations}. In the Gauss specialization, the density sign condition is $v(t)=t^p-t^c\geq0$ for $0\leq t\leq1$, which holds for $0<p<c$. Taking $\sigma=a$ and $w=c/z$ gives the positive beta mixture of $(z+ct)^{-a}$ in \eqref{eq:beta-rep} and hence the Stieltjes property for this range. The boundary $c=p$ follows from ${}_2F_1(a,p;p;w)=(1-w)^{-a}$. Their regularized representations for arbitrary parameter values do not, by themselves, imply a positive Stieltjes representation in the sector $p<0$.

For $0<x<c$, put $y=c/x>1$. Karp and Prilepkina's Theorem 3 gives the jump and average of the boundary values of the unscaled ${}_2F_1(a,p;c;y)$ in Eqs. (8) and (9), respectively. Their Corollary 2 specializes the jump formula to the Gauss case~\cite{KarpPrilepkina2017applications}. Our Perron density is $-\pi^{-1}\operatorname{Im}\{x^{-a}e^{-i\pi a}{}_2F_1(a,p;c;y+i0)\}$. It therefore uses both boundary data and the additional phase from $z^{-a}$. For $x>c$, the Gauss factor has no cut and the density reduces to \eqref{eq:rho-greater}. For $0<x<c$, combining the jump and mean formulas and simplifying gives \eqref{eq:rho-less}. Thus the 2017 formulas provide equivalent boundary data for the density, while the jump formula alone is not the displayed Perron density. The family-specific contribution here is the explicit piecewise density together with the analysis of its sign and the resulting exact Stieltjes range.
\label{rem:literature}
\end{remark}

We also verify local integrability at the joining point. Setting $E=c+b-2a-1$ and $\varepsilon=|1-x/c|$, the factors $x^{-a}$ and $x^{1-b}$ in the two density formulas stay bounded near $x=c>0$. On the lower side, \eqref{eq:euler-less} expresses the hypergeometric factor as $(1-y)^E{}_2F_1(1-a,c-a;2-b;y)$ and the two local exponents of this Gauss function at $y=1$ are $0$ and $-E$. On the upper side, \eqref{eq:euler-greater} gives $(1-y)^E{}_2F_1(c-a,c-p;c;y)$. The local exponents of this transformed Gauss function at $y=1$ are $0$ and
\[
c-(c-a)-(c-p)=a+p-c=-E.
\]
After multiplication by $(1-y)^E$, the resulting orders are therefore $E$ and $0$. The Gauss connection formula thus yields, allowing a logarithmic factor in resonant cases,
\begin{equation}
\begin{aligned}
\rho_{a,b,c}^{<}(x)&=O\!\left((1+\varepsilon^E)(1+|\log\varepsilon|)\right), && x\to c^-,\\
\rho_{a,b,c}^{>}(x)&=O\!\left((1+\varepsilon^E)(1+|\log\varepsilon|)\right), && x\to c^+.
\end{aligned}
\end{equation}
Since $c\ge a$ and $1<b<2$, $E\ge b-a-1>-1$, while $c>0$. Every displayed power is thus locally integrable in its respective one-sided neighborhood, and logarithmic factors do not change this. Hence $\rho_{a,b,c}$ is locally integrable at $x=c$.

At the endpoints, the density formulas give $\rho_{a,b,c}^{<}(x)=O(x^{1-b})$ as $x\to0^+$ and $\rho_{a,b,c}^{>}(x)\sim (\sin\pi a/\pi)x^{-a}$ as $x\to\infty$. Thus $\rho_{a,b,c}(x)/(z+x)$ is integrable at both endpoints, since $1-b>-1$ and $a>0$. The corresponding small- and large-circle contributions in the keyhole contour for $\Phi_{a,b,c}(\zeta)/(\zeta-z)$ are $O(r^{2-b})$ as $r\to0^+$ and $O(R^{-a})$ as $R\to\infty$, respectively. Near the branch point $\zeta=-c$, the same Gauss connection exponents give $\Phi_{a,b,c}(\zeta)=O((1+\delta^E)(1+|\log\delta|))$, where $\delta=|\zeta+c|$ and $E>-1$. Hence the detour contribution is $O((\delta+\delta^{E+1})(1+|\log\delta|))$ and vanishes as $\delta\to0^+$. All contour contributions therefore vanish, and the Perron inversion representation follows.

Combining the positivity and integrability estimates on both regions with the endpoint contour estimates proves Proposition~\ref{prop:core-stieltjes} and its representation is written explicitly below.

\begin{proof}[Proof of Proposition~\ref{prop:core-stieltjes}]
Combining the non-negativity established in the two regions with the Perron inversion formula gives the density representation
\begin{equation}
\Phiabc(z)=\int_0^\infty\frac{\rho_{a,b,c}(x)}{z+x}\dd x,
\qquad z\in\Ccut,
\label{eq:stieltjes-rep}
\end{equation}
where
\begin{equation}
\rho_{a,b,c}(x)=
\begin{cases}
\rho_{a,b,c}^{<}(x), & 0<x<c,\\[3pt]
\rho_{a,b,c}^{>}(x), & x>c.
\end{cases}
\label{eq:rho-piecewise}
\end{equation}
The density is non-negative for all $x>0$ and locally integrable at $x=c$. The endpoint $c=a$ follows by continuity from $c>a$, or directly from the diagonal identity. This proves the claim.
\end{proof}

\begin{theorem}[Sharp Stieltjes parameter range]
\label{thm:sharp-stieltjes}
Assume $0<a<1$, $1<b<2$, $c>0$ and set $p=a-b+1$. Then, $\Phi_{a,b,c}$ is a Stieltjes function if and only if one of the following holds
\begin{enumerate}
\item $p>0$ and $c\ge p$;
\item $p=0$ (with arbitrary $c>0$);
\item $p<0$ and $c\ge a$.
\end{enumerate}
\end{theorem}
\begin{proof}
For $p>0$ and $c>p$, the positive beta-mixture representation \eqref{eq:beta-rep} expresses $\Phi_{a,b,c}$ as a positive average of $(z+ct)^{-a}$, which is Stieltjes for $0<a<1$. At $c=p$, the identity ${}_2F_1(a,p;p;w)=(1-w)^{-a}$ gives $\Phi_{a,b,p}(z)=(z+p)^{-a}$, also Stieltjes. For $p=0$, the hypergeometric function is identically one and $\Phi_{a,b,c}(z)=z^{-a}$ for every $c>0$. If $p<0$ and $c\ge a$, sufficiency is Proposition~\ref{prop:core-stieltjes}.

It remains to exclude the other parameter values. If $p>0$ and $0<c<p$, then $c-p\in(-1,0)$, so $\Gamma(c-p)<0$. In the density formula \eqref{eq:rho-less}, all other prefactors are positive and the hypergeometric factor tends to $1$ as $x\to0^+$. Thus $\rho_{a,b,c}^{<}(x)<0$ for sufficiently small $x$, which rules out the Stieltjes property.

Now let $p<0$ and $0<c<a$. In \eqref{eq:rho-greater}, set $y=c/x$ and let $x\to c^+$ (so $y\to1^-$). The prefactor is positive. Put $E=c-a-p$. If $E>0$, Gauss summation gives
\[
{}_2F_1(a,p;c;1)=\frac{\Gamma(c)\Gamma(E)}{\Gamma(c-a)\Gamma(c-p)}<0,
\]
because $c-a\in(-1,0)$ and $c-p>0$. If $E=0$, the zero-balanced continuation has leading term $\frac{\Gamma(c)}{\Gamma(a)\Gamma(p)}[-\log(1-y)]$, which is negative and diverges to $-\infty$. If $E<0$, the dominant continuation term is
\[
{}_2F_1(a,p;c;y)\sim\frac{\Gamma(c)\Gamma(-E)}{\Gamma(a)\Gamma(p)}(1-y)^E<0,
\qquad y\to1^-,
\]
since $-1<p<0$ implies $\Gamma(p)<0$. In every case, $\rho_{a,b,c}^{>}(x)<0$ for $x>c$ sufficiently close to $c$. Hence $\Phi_{a,b,c}$ cannot be Stieltjes. This proves necessity and completes the classification.
\end{proof}

\begin{corollary}[Complete monotonicity and passivity]
Under the parameter range of Theorem~\ref{thm:sharp-stieltjes}, the restriction $s\mapsto\Phi_{a,b,c}(s)$ is completely monotone. Its inverse Laplace transform $k_{a,b,c}$ is completely monotone (hence non-negative), and the corresponding scalar relaxation law is passive. For $p<0$, Proposition~\ref{prop:cm-range} shows that complete monotonicity also holds for $0<c<a$, outside the Stieltjes range.
\end{corollary}

\begin{remark}[Passivity and two fractional edges]
The sharp Stieltjes classification includes boundary cases in which both fractional edges are not present. If $p=0$ (equivalently $b=a+1$), then $\Phi_{a,b,c}(z)=z^{-a}$ and $c$ has no effect. If $p>0$ and $c=p$, then $\Phi_{a,b,p}(z)=(z+p)^{-a}$, which is finite at $z=0$ and therefore has no singular low-frequency edge $z^{1-b}$. Thus, passivity is classified by Theorem~\ref{thm:sharp-stieltjes} and the two-edge transition interpretation applies to the nondegenerate parameter range, not every point in that classification.
\end{remark}

\begin{remark}[Integral-mixture proof and its scope]
For $p>0$ and $c>p$, the beta representation \eqref{eq:beta-rep} gives a short proof of positivity and also provides the mixture used below. The boundary $c=p$ and the case $p=0$ follow from their exact identities. For $p<0$, positivity on the classified range follows from Proposition~\ref{prop:core-stieltjes}, thus the sign changes at excluded parameters are detected by the Perron density in the proof of Theorem~\ref{thm:sharp-stieltjes}.
\end{remark}

\section{The Prabhakar diagonal}

A distinguished boundary of the Gauss atlas is given by the value $c=a$.
On this diagonal,
\begin{equation}
\Phi_{a,b,a}(z)
=
z^{-a}\F\!\left(a,a-b+1;a;-\frac{a}{z}\right).
\end{equation}
Using the property~\cite{Olver2010NIST}
\begin{equation}
\F(A,B;A;w)=(1-w)^{-B},
\end{equation}
we obtain the exact identity
\begin{equation}
\Phi_{a,b,a}(z)
=
z^{1-b}(z+a)^{-(a-b+1)},
\label{eq:prabhakar-diagonal}
\end{equation}
where no additional multiplicative constant appears.

Let us now define $\gamma=a-b+1$.
Then \eqref{eq:prabhakar-diagonal} can be written as
\begin{equation}
\Phi_{a,b,a}(z)
=
z^{\gamma-a}(z+a)^{-\gamma},
\label{eq:HN-alpha-one}
\end{equation}
that is a Prabhakar-type Laplace-domain symbol with fractional index \(\alpha=1\)~\cite{giusti2020practicalguide}. 

For the associated Prabhakar kernel $e_{\alpha,\beta}^{\gamma}(t)=t^{\beta-1}E_{\alpha,\beta}^{\gamma}(-t^\alpha)$ with $\gamma>0$, complete monotonicity is characterized exactly by $0<\alpha\le1$ and $0<\alpha\gamma\le\beta\le1$~\cite{mainardi2015completemonotonicity}. This criterion concerns the time-domain Prabhakar kernel with positive index; the present family also exhibits completely monotone extensions with $\gamma<0$. For the Havriliak--Negami (HN) model, let $\widehat{\chi}_{\rm HN}(s)=[1+(\tau_*s)^\alpha]^{-\gamma}$ denote the susceptibility with characteristic time $\tau_*$, $\Psi_{\rm HN}(t)=\mathcal{L}^{-1}\{\big(1-\widehat{\chi}_{\rm HN}(s)\big)/s\}(t)$ the relaxation function, and $\Phi_{\rm HN}(t)=\mathcal{L}^{-1}\{\widehat{\chi}_{\rm HN}(s)\}(t)=-\Psi'_{\rm HN}(t)$ the impulse-response function. In this case, the non-negative spectral representations are established  for $0<\alpha\le1$ and $0<\alpha\gamma\le1$~\cite{garrappa2016modelsofdielectric} and hence complete monotonicity of both time-domain functions. The same range makes $\widehat{\chi}_{\rm HN}$ a Stieltjes function and these HN conditions are not the condition on the general Prabhakar kernel above, but they apply to the linked HN relaxation and impulse-response functions, corresponding to $\beta=\alpha\gamma$ for the latter.
On this diagonal, $\alpha=1$ and $\beta=a\in(0,1)$, so the Prabhakar-kernel condition is $0<\gamma\le a$. Since $b>1$ already gives $\gamma=a-b+1<a$, within the present parameter box this is equivalent to $\gamma>0$, or $b<a+1$.

A fractional Prabhakar symbol is obtained by external fractional composition~\cite{giusti2020generalPrabhakar}
\begin{equation}
z=\kappa s^\alpha,
\qquad \kappa>0,\quad 0<\alpha<1,
\label{eq:fractional-composition}
\end{equation}
and this substitution should be interpreted as a Bernstein subordination step with
\begin{equation}
A=\frac{\beta}{\alpha},
\qquad
B=1+\frac{\beta}{\alpha}-\gamma,
\qquad
C=A,
\label{eq:prabhakar-identification}
\end{equation}
The Gauss parameter box $0<A<1$, $1<B<2$ maps algebraically to the strip $A-1<\gamma<A$, with $A=\beta/\alpha$. For $\gamma>0$, the standard Prabhakar-kernel complete-monotonicity conditions $0<\alpha\gamma\le\beta\le1$ reduce here to $0<\gamma\le A$, so that intersecting with the open Gauss strip gives $0<\gamma<A$. Thus this identification recovers only that part of the standard passive Prabhakar sector, and the rest of the algebraic strip is an extension with $\gamma\le0$, not the full sector.
 Up to scale factors,
\begin{equation}
\Phi_{A,B,A}(\kappa s^\alpha)
\propto
s^{\alpha\gamma-\beta}(s^\alpha+\lambda)^{-\gamma},
\label{eq:prabhakar-recovery}
\end{equation}
which has the Prabhakar symbol form \eqref{eq:prabhakar-symbol}, within this Gauss parameter box, and it lies in the standard passive Prabhakar-kernel sector when $0<\gamma<A$.

Since $s\mapsto\kappa s^\alpha$ is a complete Bernstein function and $z\mapsto\Phi_{A,B,A}(z)$ is Stieltjes, their composition $s\mapsto\Phi_{A,B,A}(\kappa s^\alpha)$ is Stieltjes~\cite{Schilling2010bernstein}. Thus the subordinated symbol is Stieltjes, which is stronger than complete monotonicity. It follows that $s\mapsto s\Phi_{A,B,A}(\kappa s^\alpha)$ is a complete Bernstein function and its reciprocal $s\mapsto1/[s\Phi_{A,B,A}(\kappa s^\alpha)]$ is Stieltjes. The latter is the Laplace transform of the Sonine partner of the subordinated kernel, so the standard Sonine-pair conclusions apply.

\section{Havriliak--Negami boundary and spectral emergence}

Assume $p=a-b+1>0$. Since $b>1$, we have $0<p<a$. For $c>p$, the beta representation \eqref{eq:beta-rep} shows that $\Phi_{a,b,c}$ is a mixture of shifted fractional kernels $(z+ct)^{-a}$, with $T\sim\mathrm{Beta}(p,c-p)$. As $c\to p^+$, this beta law converges weakly to a point mass at $t=1$, and
\begin{equation}
\Phi_{a,b,p}(z)=(z+p)^{-a}.
\label{eq:hn-boundary}
\end{equation}
After the Bernstein subordination $z=\kappa s^\alpha$, normalization by $p^a$ gives
\[
p^a\Phi_{a,b,p}(\kappa s^\alpha)=\left[1+\left(\frac{\kappa}{p}\right)s^\alpha\right]^{-a},
\]
the HN susceptibility with shape parameter $a$ and characteristic-time scale satisfying $\tau_*^\alpha=\kappa/p$. In the standard Prabhakar notation \eqref{eq:prabhakar-symbol}, this HN boundary has $\gamma=a$ and $\beta=\alpha a$.
The threshold at $x=p$ below refers to the spectral density of the base symbol $\Phi_{a,b,p}(z)$, before subordination. For $0<\alpha<1$, the subordinated HN susceptibility has spectral support on all positive rates: the fractional power $s^\alpha$ introduces a branch cut along the negative real axis, and its spectral density is positive for every rate $r>0$. (For $\alpha=1$, the subordination is a linear rescaling and the positive threshold remains.)

The same Gauss family contains the Prabhakar diagonal at $c=a$, with $\gamma=p$ and $\beta=\alpha a$ after the same subordination, and tends to Tricomi's $U(a,b,z)$ as $c\to\infty$. For $p>0$ the ordering is therefore
\[
\boxed{\quad c=p:\ \mathrm{HN}\qquad\longrightarrow\qquad c=a:\ \mathrm{Prabhakar}\qquad\longrightarrow\qquad c\to\infty:\ U(a,b,z).\quad}
\]
The first endpoint is a degenerate Prabhakar/HN case: its low-frequency response is finite, so it does not retain the second fractional edge of the interior family.

The beta mixture also gives the spectral density directly. Since each $(z+ct)^{-a}$ has a positive Stieltjes density supported on $x>ct$, Tonelli's theorem yields
\begin{equation}
\rho_{a,b,c}(x)=\frac{\sin(\pi a)}{\pi B(p,c-p)}\int_0^{\min(x/c,1)}t^{p-1}(1-t)^{c-p-1}(x-ct)^{-a}\,\dd t,
\qquad c>p,\ x>0.
\label{eq:rho-beta-mixture}
\end{equation}
At the HN boundary, the base density instead has a positive threshold:
\begin{equation}
\rho_{a,b,p}(x)=\frac{\sin(\pi a)}{\pi}(x-p)^{-a}\,\mathbf{1}_{(p,\infty)}(x).
\label{eq:rho-hn}
\end{equation}
For every $c>p$, the integration interval in \eqref{eq:rho-beta-mixture} is nonempty for each $x>0$, so the base spectrum has support down to arbitrarily small positive rates. Leaving the HN boundary therefore removes the base kernel's spectral threshold; this is not merely a change in the width of an otherwise fixed base spectrum.

In the time domain, the same mixture gives
\begin{equation}
k_{a,b,c}(t)=\frac{t^{a-1}}{\Gamma(a)B(p,c-p)}\int_0^1 t_0^{p-1}(1-t_0)^{c-p-1}e^{-ct_0t}\,\dd t_0,
\qquad c>p,
\label{eq:k-beta-mixture}
\end{equation}
where $t_0$ is the mixture variable. Watson's lemma at $t_0=0$ recovers the algebraic tail in \eqref{eq:k-large-t}.
At $c=p$, \eqref{eq:hn-boundary} instead gives $k_{a,b,p}(t)=t^{a-1}e^{-pt}/\Gamma(a)$, an exponentially attenuated base kernel. If $c=p+\varepsilon$, the amplitude of the algebraic tail satisfies
\begin{equation}
\frac{\Gamma(p+\varepsilon)(p+\varepsilon)^{-p}}{\Gamma(a)\Gamma(\varepsilon)}\sim \frac{\Gamma(p)p^{-p}}{\Gamma(a)}\varepsilon,
\qquad \varepsilon\to 0^+.
\label{eq:tail-onset}
\end{equation}
Thus the long-time algebraic component of the base kernel emerges with amplitude proportional to the distance from the HN boundary. For $0<\alpha<1$, define the subordinated kernel $k^{(\alpha)}_{a,b,c}=\mathcal{L}^{-1}\{\Phi_{a,b,c}(\kappa s^\alpha)\}$. The small-$s$ expansions and Karamata's Tauberian theorem with the monotone density theorem give
\[
k^{(\alpha)}_{a,b,p}(t)\sim \frac{a\kappa p^{-a-1}\alpha}{\Gamma(1-\alpha)}t^{-1-\alpha},\qquad
k^{(\alpha)}_{a,b,c}(t)\sim \frac{C_{a,b,c}\kappa^{1-b}}{\Gamma(\alpha(b-1))}t^{\alpha(b-1)-1}\quad(c>p),
\qquad t\to\infty.
\]
The HN tail is integrable and its total mass is $\int_0^\infty k^{(\alpha)}_{a,b,p}(t)\,\dd t=p^{-a}$. For $c>p$, $0<\alpha(b-1)<1$, so the tail is non-integrable and the static response diverges. Thus the finite-versus-divergent static response, and the associated tail exponents, distinguish the HN boundary from the interior even after fractional subordination~\cite[Section 1.7]{BinghamGoldieTeugels1987}.

\section{Sonine pair, complete Bernstein symbol, and L\'evy density}

The Stieltjes representation \eqref{eq:stieltjes-rep} supplies the positive spectral measure used in the constructions below.

Let us define the time-domain memory kernel
\begin{equation}
k_{a,b,c}(t)
=
\mathcal{L}^{-1}\{\Phi_{a,b,c}\}(t)
=
\int_0^\infty e^{-xt}\rho_{a,b,c}(x)\dd x, \qquad t>0
\label{eq:k-time}
\end{equation}
which, being the Laplace transform of a non-negative measure, is non-negative and completely monotone by Bernstein's theorem.
For $\operatorname{Re}s>0$, the Laplace-transform formula for Kummer's function~\cite[Eq. 13.10.3]{Olver2010NIST}, with Laplace variable $s$, power parameter $a$, and argument parameter $-c$, gives $\mathcal{L}\{t^{a-1}{}_1F_1(p;c;-ct)\}(s)=\Gamma(a)s^{-a}{}_2F_1(a,p;c;-c/s)$ after cancellation of the regularization factors. Hence the inverse Laplace transform has the equivalent closed form
\begin{equation}
{k_{a,b,c}(t)=\frac{t^{a-1}}{\Gamma(a)}\,{}_1F_1(p;c;-ct),\qquad p=a-b+1,\quad t>0.}
\label{eq:k-kummer}
\end{equation}

For fixed $t\ge0$, the confluent limit ${}_1F_1(p;c;-ct)\to(1+t)^{-p}$ as $c\to\infty$ yields
\begin{equation}
k_{a,b,\infty}(t)=\frac{t^{a-1}}{\Gamma(a)}(1+t)^{b-a-1},
\label{eq:k-tricomi}
\end{equation}
whose Laplace transform is $U(a,b,s)$. On the diagonal $c=a$,
\begin{equation}
k_{a,b,a}(t)=t^{a-1}E_{1,a}^{p}(-at),\qquad E_{1,a}^{p}(z)=\frac{{}_1F_1(p;a;z)}{\Gamma(a)},
\label{eq:k-prabhakar}
\end{equation}
the standard Prabhakar kernel when $p>0$, and its continuous hypergeometric extension for other $p$.
The endpoint expansions, for fixed admissible parameters, are
\begin{align}
k_{a,b,c}(t)&=\frac{t^{a-1}}{\Gamma(a)}\left[1-pt+\frac{p(p+1)c}{2(c+1)}t^2+O(t^3)\right],&&t\to0^+,\label{eq:k-small-t}\\
k_{a,b,c}(t)&\sim\frac{\Gamma(c)c^{-p}}{\Gamma(a)\Gamma(c-p)}t^{b-2},&&t\to\infty,\quad c\ne p.\label{eq:k-large-t}
\end{align}
For fixed admissible parameters away from the HN boundary $c=p>0$, this algebraic asymptotic holds on both sides of $c=p$. When $0<c<p$, its coefficient is negative, as used in Proposition~\ref{prop:cm-range} to exclude complete monotonicity. At the HN boundary, the coefficient contains $\Gamma(c-p)=\Gamma(0)$ and the asymptotic formula does not apply; instead, the exact identity \eqref{eq:hn-boundary} gives
\[
k_{a,b,p}(t)=\frac{t^{a-1}}{\Gamma(a)}e^{-pt},
\]
which has exponentially tempered decay.

\begin{proposition}[Exact complete-monotonicity range]
\label{prop:cm-range}
Assume $0<a<1$, $1<b<2$, and $c>0$, and set $p=a-b+1$. Then $\Phi_{a,b,c}$ is completely monotone on $(0,\infty)$ if and only if $c\ge p$. For $p<0$, this includes all $c>0$; when $0<c<a$, $\Phi_{a,b,c}$ is completely monotone but not Stieltjes.
\end{proposition}
\begin{proof}
If $p>0$ and $c\ge p$, complete monotonicity follows from the Stieltjes representation in Theorem~\ref{thm:sharp-stieltjes}. If $p=0$, the identity $\Phi_{a,b,c}(s)=s^{-a}$ gives complete monotonicity for every $c>0$.

Now suppose $p<0$. The Laplace-transform identity above gives, for $s>0$,
\[
\Phi_{a,b,c}(s)=\frac{1}{\Gamma(a)}\int_0^\infty e^{-st}t^{a-1}{}_1F_1(p;c;-ct)\,\dd t.
\]
Kummer's transformation gives
\[
{}_1F_1(p;c;-ct)=e^{-ct}{}_1F_1(c-p;c;ct)>0,
\]
because $c-p>0$, $c>0$, and every coefficient of the series on the right is positive for $t>0$. Hence $k_{a,b,c}(t)>0$ and its Laplace transform $\Phi_{a,b,c}$ is completely monotone.

Finally, suppose $p>0$ and $0<c<p$. Kummer's large-argument asymptotic gives
\[
k_{a,b,c}(t)\sim
\frac{\Gamma(c)c^{-p}}{\Gamma(a)\Gamma(c-p)}t^{b-2},
\qquad t\to\infty.
\]
Since $c-p\in(-1,0)$, we have $\Gamma(c-p)<0$, so $k_{a,b,c}(t)$ is eventually negative. If $\Phi_{a,b,c}$ were completely monotone, Bernstein's theorem would represent it as the Laplace transform of a positive measure. Since $\Phi_{a,b,c}(s)\to0$ as $s\to\infty$ and also equals the Laplace transform of $k_{a,b,c}(t)\,\dd t$, uniqueness of the Laplace transform would identify that measure with $k_{a,b,c}(t)\,\dd t$. This contradicts the eventual negativity of $k_{a,b,c}$. Thus $\Phi_{a,b,c}$ is not completely monotone in this remaining region.
\end{proof}

Since \(\Phi_{a,b,c}\) is Stieltjes, the function
\begin{equation}
\psi_{a,b,c}(s)=s\Phi_{a,b,c}(s)
\label{eq:cbf-symbol}
\end{equation}
is a complete Bernstein function. Using \eqref{eq:stieltjes-rep}, also~\eqref{eq:cbf-symbol} admits the following relaxation-mode representation
\begin{equation}
\psi_{a,b,c}(s)
=
\int_0^\infty \frac{s}{s+x}\rho_{a,b,c}(x)\dd x.
\label{eq:cbf-rep}
\end{equation}
Equivalently, since
\begin{equation}
\frac{s}{s+x}
=
\int_0^\infty (1-e^{-st})xe^{-xt}\dd t,
\end{equation}
the L\'evy density associated with the complete Bernstein symbol \(\psi_{a,b,c}\) can be written as
\begin{equation}
\nu_{a,b,c}(t)
=
\int_0^\infty xe^{-xt}\rho_{a,b,c}(x)\dd x.
\label{eq:levy-density}
\end{equation}
The complete Bernstein symbol $\psi_{a,b,c}$ therefore corresponds to a subordinator and its L\'evy density is determined by the same Stieltjes spectrum, as a standard consequence of the complete Bernstein representation.

The Sonine partner \(\ell_{a,b,c}\) is defined in the Laplace domain by
\begin{equation}
\widetilde{\ell}_{a,b,c}(s)
=
\frac{1}{s\Phi_{a,b,c}(s)}
=
\frac{1}{\psi_{a,b,c}(s)} ,
\label{eq:sonine-partner}
\end{equation}
Since the reciprocal of a complete Bernstein function is Stieltjes, $\widetilde{\ell}_{a,b,c}$ is Stieltjes and its inverse Laplace transform $\ell_{a,b,c}$ is completely monotone. In addition,
\begin{equation}
\widetilde{k}_{a,b,c}(s)\widetilde{\ell}_{a,b,c}(s)
=
\Phi_{a,b,c}(s)\frac{1}{s\Phi_{a,b,c}(s)}
=
\frac{1}{s},
\end{equation}
and therefore
\begin{equation}
(k_{a,b,c}*\ell_{a,b,c})(t)=1,
\qquad t>0,
\label{eq:sonine-pair}
\end{equation}
concluding that the pair \((k_{a,b,c},\ell_{a,b,c})\) is a Sonine pair in the standard generalized fractional-calculus sense~\cite{kochubei2011generalFC,luchko2021generalFC}.

Because $\ell_{a,b,c}$ is completely monotone, it is non-negative and non-increasing. Define $U(t)=\int_0^t\ell_{a,b,c}(u)\,\dd u$, so that $\widetilde{\ell}_{a,b,c}$ is the Laplace--Stieltjes transform of $U$. Karamata's Tauberian theorem gives the corresponding asymptotics of $U$, and the monotone density theorem then recovers those of $\ell_{a,b,c}$; both results apply at zero and infinity under the stated monotonicity hypotheses~\cite[Section 1.7]{BinghamGoldieTeugels1987}. Indeed, $\Phi_{a,b,c}(s)\sim s^{-a}$ as $s\to\infty$, so $\widetilde{\ell}_{a,b,c}(s)\sim s^{a-1}$, while for $c>p$ the low-frequency edge $\Phi_{a,b,c}(s)\sim C_{a,b,c}s^{1-b}$ gives $\widetilde{\ell}_{a,b,c}(s)\sim C_{a,b,c}^{-1}s^{b-2}$. These yield, respectively, the small- and large-time asymptotics
\begin{align}
\ell_{a,b,c}(t)\sim&\frac{t^{-a}}{\Gamma(1-a)} , \quad &&t \to0^+,\label{eq:ell-asymptotics-s} \\ 
\ell_{a,b,c}(t)\sim&\frac{t^{1-b}}{C_{a,b,c}\Gamma(2-b)} , \quad &&t\to\infty,\quad c>p. \label{eq:ell-asymptotics-l}
\end{align}
The restriction $c>p$ is again necessary: at the HN boundary $c=p>0$, the low-frequency singular edge used to obtain \eqref{eq:ell-asymptotics-l} is absent. In this case, $\widetilde{\ell}_{a,b,p}(s)=(s+p)^a/s$, and Karamata's Tauberian theorem together with the monotone density theorem~\cite[Section 1.7]{BinghamGoldieTeugels1987} gives
\[
\ell_{a,b,p}(t)\longrightarrow p^a,\qquad t\to\infty.
\]
As a numerical check, we inverted $\widetilde\ell(s)=s^{a-1}/{}_2F_1(a,p;c;-c/s)$ by the Stehfest method in 70-digit arithmetic. The values in Table~\ref{tab:ell-numerics} use 14 terms, and repeating with 12 terms changes them by less than $5\times10^{-6}$ relative across the displayed points.
\begin{table}[htbp]
\centering
\begin{tabular}{c|ccc}
$(a,b,c)$ & $\ell(0.3)$ & $\ell(1)$ & $\ell(3)$ \\
\hline
$(0.6,1.35,0.9)$ & $1.026042$ & $0.587890$ & $0.388085$ \\
$(0.6,1.75,1.2)$ & $0.871453$ & $0.375470$ & $0.158162$
\end{tabular}
\caption{Numerical inverse Laplace values of the Sonine partner $\ell_{a,b,c}(t)$ for two admissible parameter triples. The inversion uses the Stehfest method with 14 terms and 70-digit arithmetic.}\label{tab:ell-numerics}
\end{table}

The explicit piecewise spectral density, whose positivity we analyze here, is the family-specific ingredient, and the complete Bernstein and Sonine properties above follow from standard theory. Within the established generalized fractional-calculus framework, one may define a Caputo-type derivative~\cite{kochubei2011generalFC,luchko2021generalFC,luchko2024soninFC}
\begin{equation}
(^C\mathcal{D}^{\Phi}_{t}f)(t)
=
\int_0^t k_{a,b,c}(t-\tau)f'(\tau)\dd\tau,
\label{eq:caputo-gauss}
\end{equation}
and the associated fractional integral
\begin{equation}
(\mathcal{I}^{\Phi}_{t}f)(t)
=
\int_0^t \ell_{a,b,c}(t-\tau)f(\tau)\dd\tau.
\label{eq:integral-gauss}
\end{equation}
Furthermore, by \eqref{eq:sonine-pair}, these operators are inverse to each other under the usual initial-condition conventions~\cite{kochubei2011generalFC,luchko2021generalFC,luchko2024soninFC}. The Gauss-hypergeometric family thus supplies a new kernel pair within this established framework, interpolating between the Prabhakar and Tricomi regimes.

\section{Transition geometry relative to standard Prabhakar}

For $s>0$, define the effective logarithmic slope
\begin{equation}
q_{a,b,c}(s)=-\frac{\dd\log\Phi_{a,b,c}(s)}{\dd\log s}=-\frac{s\Phi'_{a,b,c}(s)}{\Phi_{a,b,c}(s)}.
\label{eq:q-effective}
\end{equation}
For the two-edge sector $p>0$, $q(0^+)=b-1=a-p$ and $q(\infty)=a$. For $\theta\in\{0.1,0.5,0.9\}$, define $s_\theta$ as the smallest positive solution of $q(s_\theta)=a-p+\theta p$. For a monotone transition, its lower and upper logarithmic half-widths are $H_-=\log_{10}(s_{50}/s_{10})$ and $H_+=\log_{10}(s_{90}/s_{50})$, so that the total width is $W_{10-90}=H_-+H_+$. This separates asymmetry from total width. The HN boundary $c=p$ is excluded from this two-edge measure because its low-frequency slope is zero.

The fairest standard-Prabhakar comparison fixes the same two edge exponents. In the notation of \eqref{eq:prabhakar-symbol}, write
\begin{equation}
\Phi_{\rm P}(s)=s^{-a}\left(1+\lambda s^{-\nu}\right)^{-p/\nu},
\qquad 0<\nu\le1,\quad \lambda>0,
\label{eq:fixed-edge-prabhakar}
\end{equation}
which corresponds to Prabhakar parameters $(\alpha,\beta,\gamma)=(\nu,a,p/\nu)$ and satisfies the standard complete-monotonicity conditions $0<\alpha\gamma=p\le\beta=a\le1$. Its effective slope is
\begin{equation}
q_{\rm P}(s)=a-\frac{p\lambda}{s^\nu+\lambda}.
\label{eq:q-prabhakar}
\end{equation}
The 50\% crossing is $s_{50}=\lambda^{1/\nu}$, and direct solution of the 10\% and 90\% crossing equations gives
\begin{equation}
H_-^{\rm P}=H_+^{\rm P}=\frac{\log_{10}9}{\nu},\qquad
W_{10-90}^{\rm P}=\frac{\log_{10}81}{\nu}.
\label{eq:prabhakar-symmetric-width}
\end{equation}
Thus the standard fixed-edge Prabhakar symbol can adjust total width and location, but its logarithmic half-widths are always equal.

The Gauss family does not obey this symmetry. For $p>0$ and $c>p$, differentiating the beta-mixture representation \eqref{eq:beta-rep} gives
\begin{equation}
q_{a,b,c}(s)=a s\,
\frac{\displaystyle\int_0^1 t^{p-1}(1-t)^{c-p-1}(s+ct)^{-a-1}\,\dd t}
{\displaystyle\int_0^1 t^{p-1}(1-t)^{c-p-1}(s+ct)^{-a}\,\dd t}.
\label{eq:q-beta-mixture}
\end{equation}
For $a=0.6$, $b=1.2$ (so $p=0.4$), numerical evaluation yields the crossing locations and half-widths in Table~\ref{tab:crossover-shape}. The Prabhakar comparator is chosen to match both the total width and the 50\% crossing of the Gauss case $c=2$. Despite this match, its two half-widths remain equal, while the Gauss transition is markedly asymmetric.
\begin{table}[htbp]
\centering
\begin{tabular}{l|ccccc}
Model and parameters & $s_{10}$ & $s_{50}$ & $s_{90}$ & $H_-$ & $H_+$\\
\hline
Gauss, $c=a=0.6$ & $0.066667$ & $0.6000$ & $5.400$ & $0.9542$ & $0.9542$\\
Gauss, $c=2$ & $5.6075\times10^{-4}$ & $0.2340$ & $4.795$ & $2.6204$ & $1.3116$\\
Prabhakar matched to Gauss $c=2$ & $0.002530$ & $0.2340$ & $21.64$ & $1.9660$ & $1.9660$\\
Gauss, $c=10$ & $3.2415\times10^{-4}$ & $0.1627$ & $4.407$ & $2.7006$ & $1.4328$\\
Tricomi limit & $2.9206\times10^{-4}$ & $0.1502$ & $4.294$ & $2.7112$ & $1.4562$
\end{tabular}
\caption{Logarithmic transition half-widths for fixed edge slopes $0.2$ and $0.6$. The matched Prabhakar curve has the same total width and midpoint as Gauss at $c=2$, isolating the asymmetry difference.}
\label{tab:crossover-shape}
\end{table}

Theorem~\ref{thm:sharp-stieltjes} contains a further qualitative effect, beyond asymmetric broadening.
\begin{proposition}[Nonmonotone effective slope in the Stieltjes sector]
\label{prop:nonmonotone-slope}
Let $0<a<1$, $1<b<2$, $p=a-b+1>0$, and $p<c<a$. Then $\Phi_{a,b,c}$ is Stieltjes, but its effective slope $q_{a,b,c}$ is not monotone on $(0,\infty)$. More precisely, with $r=a-p=b-1\in(0,1)$,
\[
q_{a,b,c}(s)=r-r\frac{D_{a,b,c}}{C_{a,b,c}}s^r+o(s^r)<r
\quad\text{as }s\to 0^+,
\]
where $C_{a,b,c}>0$ and $D_{a,b,c}>0$ are given in the proof.
\end{proposition}
\begin{proof}
The Stieltjes property follows from Theorem~\ref{thm:sharp-stieltjes}, since $p>0$ and $c>p$. The large-argument continuation of the Gauss function gives the low-frequency expansion
\begin{equation}
\Phi_{a,b,c}(s)=C_{a,b,c}s^{-r}+D_{a,b,c}+O(s^{1-r}),\qquad s\to0^+,
\label{eq:two-term-low}
\end{equation}
with
\begin{align}
C_{a,b,c}&=\frac{\Gamma(c)\Gamma(a-p)c^{-p}}{\Gamma(a)\Gamma(c-p)}>0,\\
D_{a,b,c}&=\frac{\Gamma(c)\Gamma(p-a)c^{-a}}{\Gamma(p)\Gamma(c-a)}>0.
\label{eq:C-D-low}
\end{align}
Indeed, both $p-a$ and $c-a$ lie in $(-1,0)$, so the gamma factors in the ratio defining $D_{a,b,c}$ are both negative. The continuation formula is a convergent Frobenius expansion in these local powers and can be differentiated termwise. Substitution into \eqref{eq:q-effective} yields the stated small-$s$ expansion. Since $q_{a,b,c}(s)\to a>r$ as $s\to\infty$, while $q_{a,b,c}(s)<r$ for sufficiently small positive $s$, it cannot be monotone.
\end{proof}

For the representative point $a=0.6$, $b=1.2$, $p=0.4$, $c=0.5$, direct quadrature of \eqref{eq:q-beta-mixture} gives
\[
\min_{s>0}q_{a,b,c}(s)\simeq0.15775\quad\text{at }s\simeq7.997\times10^{-3},
\]
below its low-frequency limit $b-1=0.2$. Stieltjes positivity nevertheless holds because $p>0$ and $c\ge p$. The standard Prabhakar slope \eqref{eq:q-prabhakar} is strictly monotone and cannot reproduce this undershoot. The distinction is specifically relative to the standard fixed-edge Prabhakar symbol, while no claim is made that all passive memory families lack such profiles.

The sharp Stieltjes range also includes $p<0$, $c\ge a$, for which $b-1>a$: the low-frequency effective slope then exceeds the high-frequency slope. This reversed orientation is unavailable in the conventional passive Prabhakar sector with $\alpha\gamma=p>0$, but it is already present in Tricomi's limiting family. We therefore regard it as an additional passive regime covered by the Gauss classification, not as a feature unique to Gauss.

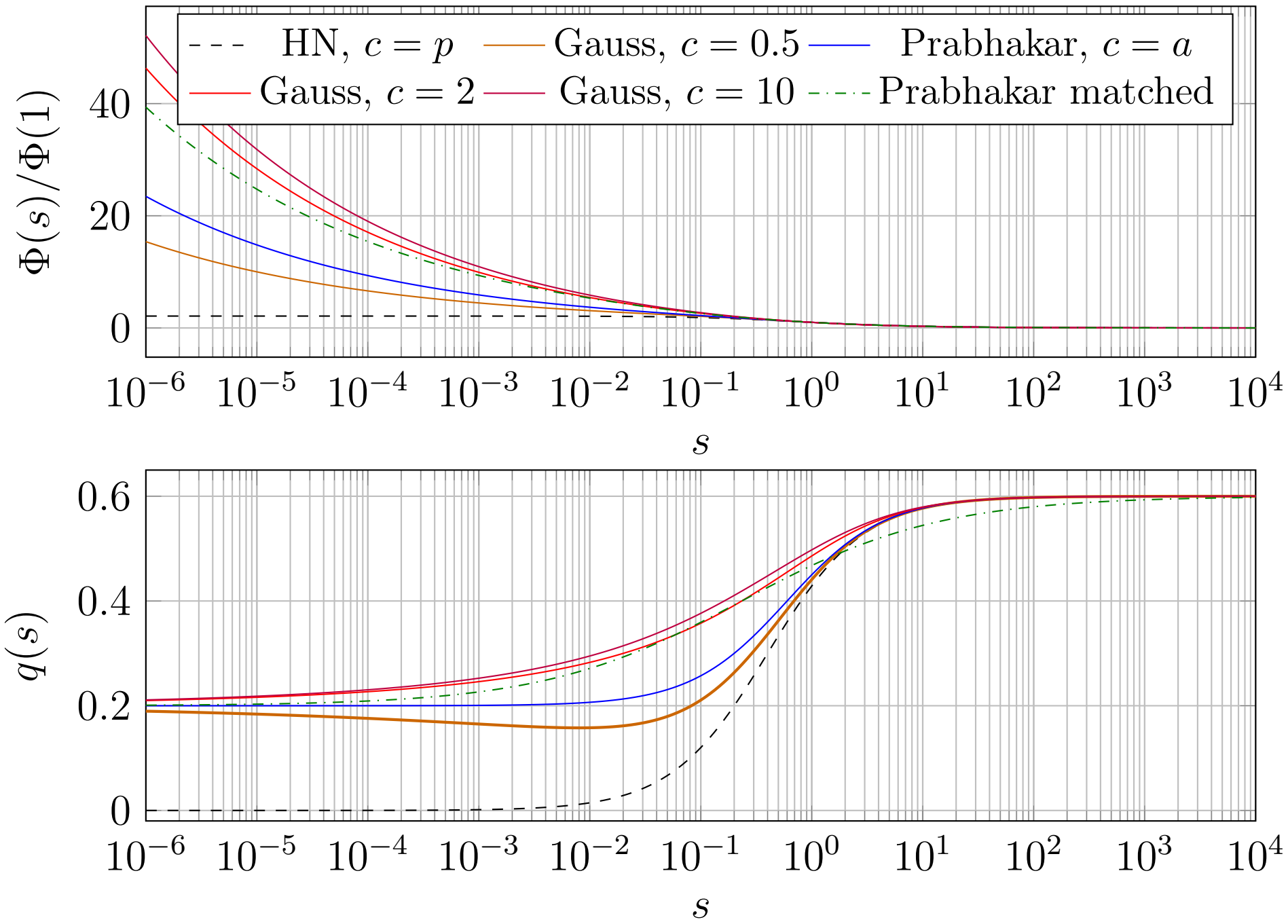
\begin{figure}[htbp]
\centering
\begin{tikzpicture}
\begin{groupplot}[group style={group size=1 by 2, vertical sep=1.1cm}, width=0.82\linewidth, height=5cm, xmode=log, xmin=1e-6, xmax=1e4, grid=both, xlabel={$s$}, legend columns=3, legend style={font=\small}]
\nextgroupplot[ylabel={$\Phi(s)/\Phi(1)$}]
\addplot[black,dashed] table[x=s,y=phi_hn] {gauss-transition.dat}; \addlegendentry{HN, $c=p$}
\addplot[orange!80!black] table[x=s,y=phi_c05] {gauss-transition.dat}; \addlegendentry{Gauss, $c=0.5$}
\addplot[blue] table[x=s,y=phi_diag] {gauss-transition.dat}; \addlegendentry{Prabhakar, $c=a$}
\addplot[red] table[x=s,y=phi_c2] {gauss-transition.dat}; \addlegendentry{Gauss, $c=2$}
\addplot[purple] table[x=s,y=phi_c10] {gauss-transition.dat}; \addlegendentry{Gauss, $c=10$}
\addplot[green!50!black,dashdotted] table[x=s,y=phi_prabhakar] {gauss-transition.dat}; \addlegendentry{Prabhakar matched}
\nextgroupplot[ylabel={$q(s)$}, ymin=-0.02, ymax=0.65]
\addplot[black,dashed] table[x=s,y=q_hn] {gauss-transition.dat};
\addplot[orange!80!black,thick] table[x=s,y=q_c05] {gauss-transition.dat};
\addplot[blue] table[x=s,y=q_diag] {gauss-transition.dat};
\addplot[red] table[x=s,y=q_c2] {gauss-transition.dat};
\addplot[purple] table[x=s,y=q_c10] {gauss-transition.dat};
\addplot[green!50!black,dashdotted] table[x=s,y=q_prabhakar] {gauss-transition.dat};
\end{groupplot}
\end{tikzpicture}
\caption{Normalized responses and effective slopes for $a=0.6$, $b=1.2$. The HN boundary $c=p=0.4$ has low-frequency slope zero because its second edge degenerates. The matched Prabhakar comparator has the same edge slopes, total 10--90 width, and midpoint as Gauss at $c=2$. The Gauss curve at $c=0.5$ has a nonmonotone slope despite Stieltjes positivity.}
\label{fig:transition-v4}
\end{figure}

\begin{figure}[htbp]
\centering
\begin{tikzpicture}
\begin{axis}[width=0.82\linewidth,height=7cm,xmode=log,ymode=log,xmin=1e-3,xmax=1e1,ymin=1e-3,ymax=1e2,unbounded coords=jump,grid=both,xlabel={$x$},ylabel={$\rho_{a,b,c}(x)$},legend columns=2,legend style={font=\small}]
\addplot[black,dashed] table[x=x,y=rho_hn] {gauss-density.dat}; \addlegendentry{HN, $c=p$}
\addplot[orange!80!black] table[x=x,y=rho_c05] {gauss-density.dat}; \addlegendentry{Gauss, $c=0.5$}
\addplot[blue] table[x=x,y=rho_diag] {gauss-density.dat}; \addlegendentry{Prabhakar, $c=a$}
\addplot[red] table[x=x,y=rho_c2] {gauss-density.dat}; \addlegendentry{Gauss, $c=2$}
\end{axis}
\end{tikzpicture}
\caption{Base spectral densities for $a=0.6$, $b=1.2$. The HN base density vanishes below its threshold $x=p=0.4$, whereas each $c>p$ base density has support on all $x>0$. After fractional subordination with $0<\alpha<1$, the HN spectral support also extends to all positive rates. The HN base threshold behaves as $(x-p)^{-a}$, while the integrable singularities at $x=0.5$ and $x=a=0.6$ behave as $|x-c|^{-0.5}$ and $|x-a|^{-0.4}$, respectively. The plotted gaps omit the singular points themselves and their finite plotted heights are not physical peak heights.}
\label{fig:spectrum-v4}
\end{figure}
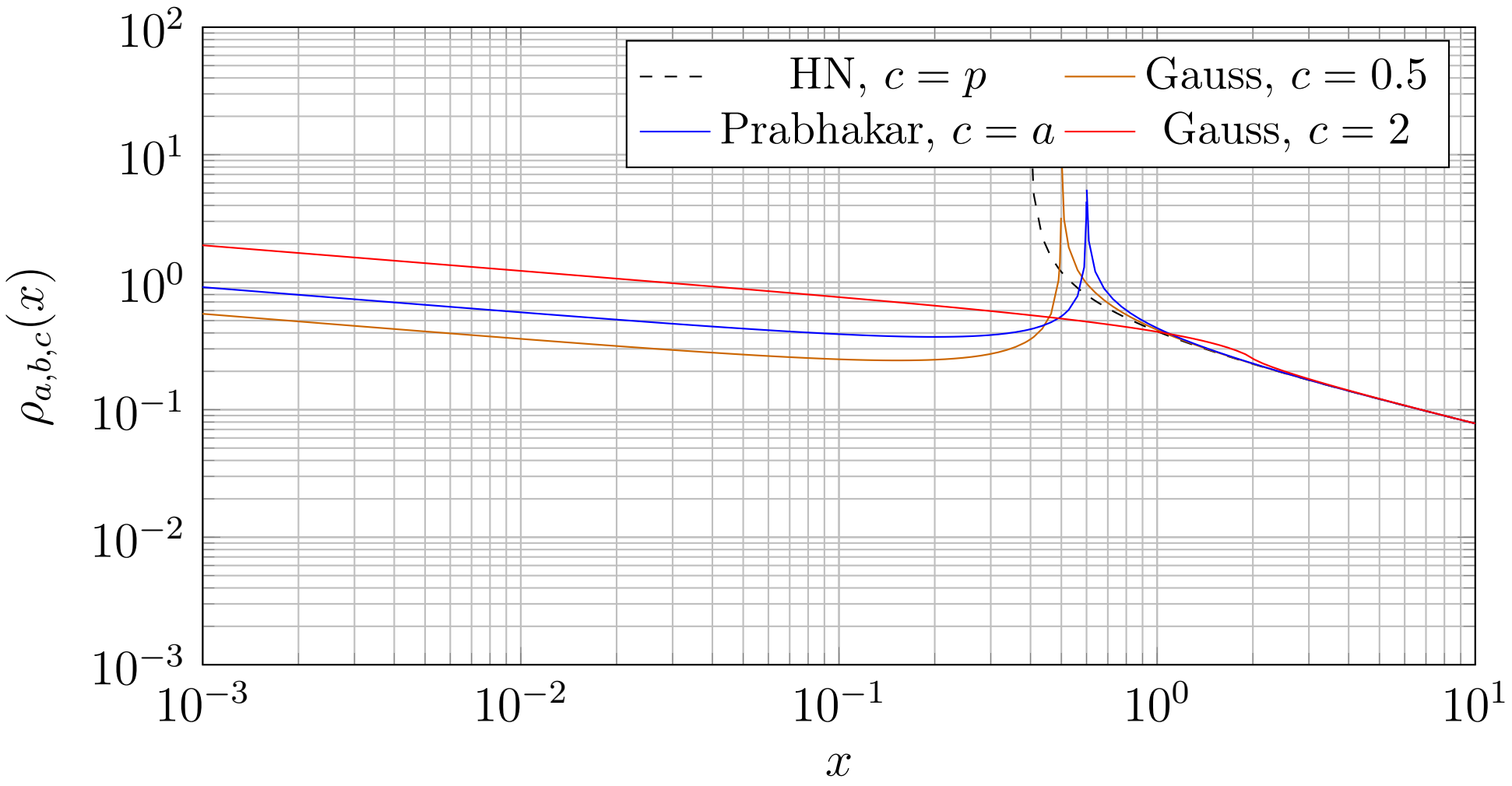

Figure~\ref{fig:transition-v4} compares the HN boundary, the two-edge Gauss family, and the matched Prabhakar curve. Figure~\ref{fig:spectrum-v4} shows the associated change in spectral support and identifies the integrable singularities at the HN threshold and at the two displayed Gauss branch points. The script and numerical data used to produce these results are available in the accompanying repository~\cite{colombaro2026GitHubG}.

For large $c$, the finite-parameter family approaches the Tricomi limit, so $c$ can become weakly identifiable in finite-band, noisy data. A practical fit can fix or jointly estimate the two edge slopes and profile the residual error over $c$, where a flat profile near the Tricomi limit signals that the data resolve the crossover but not its finite-$c$ departure from $U(a,b,s)$. The additional nonmonotone sector may be tested by checking whether the effective slope of the fitted model on $s>0$ undershoots its low-frequency edge before rising toward its high-frequency limit.

\section{Conclusion}

The Gauss-hypergeometric family \eqref{eq:phi-p} places several familiar relaxation symbols on a single passive parameter path when $p=a-b+1>0$. At $c=p$ it gives the HN susceptibility after fractional subordination, at $c=a$ it gives the Prabhakar diagonal, and as $c\to\infty$ it converges to Tricomi's $U(a,b,z)$. Since HN is itself a special Prabhakar case, this is a nested connection through one Gauss family, rather than a claim that the three classical models are unrelated.

The positive beta mixture explains a physical change along this path. The HN base kernel has a spectral threshold at $x=p$ and decays exponentially; after fractional subordination with $0<\alpha<1$, its spectrum extends to arbitrarily small positive rates, yet its response kernel has an integrable $t^{-1-\alpha}$ tail and finite total mass. For every $c>p$, the base spectrum already reaches arbitrarily small rates and the base kernel has the algebraic tail \eqref{eq:k-large-t}, whose amplitude vanishes linearly as $c\to p^+$. After subordination, this interior regime has a non-integrable $t^{\alpha(b-1)-1}$ tail and divergent static response. Thus the HN boundary and the interior retain distinct long-time response behavior even after subordination.

At fixed nondegenerate edge exponents, a standard passive Prabhakar symbol has a symmetric logistic effective slope. The Gauss family admits unequal logarithmic half-widths and, in the Stieltjes sector $p<c<a$, a rigorously nonmonotone slope. These are distinctions relative to the standard fixed-edge Prabhakar symbol and we make no claim that they are unique among all passive memory models. The explicit spectral density and sharp Stieltjes classification support these comparisons, while the associated complete Bernstein, Lévy, and Sonine structures follow from general theory.

Further work can test whether asymmetric and nonmonotone profiles improve identification of broad relaxation spectra in finite-band data, and can develop network realizations for the newly available positive spectra.

\section*{Declaration of competing interest}
\noindent The authors declare that they have no known competing financial interests or personal relationships that could have appeared to influence the work reported in this paper.

\section*{Declaration of generative AI and AI-assisted technologies in the manuscript preparation process}
\noindent During the preparation of this work the authors used ChatGPT, OpenAI in order to improve readability, clarity, and language editing. After using this tool, the authors reviewed and edited the content as needed and take full responsibility for the content of the published article.

\section*{Acknowledgments}

\noindent The work of I. C. has been carried out in the framework of the activities of the Italian National Group of Mathematical Physics (GNFM), INdAM.

\bibliographystyle{unsrt}
\bibliography{bib-fract}

\end{document}